\documentclass[11pt,a4paper]{article}

\usepackage[utf8]{inputenc}
\usepackage[T1]{fontenc}
\usepackage{amsmath,amssymb}
\usepackage{graphicx}
\usepackage{booktabs}
\usepackage{xcolor}
\usepackage[margin=2.4cm]{geometry}
\usepackage[colorlinks=true,linkcolor=blue,citecolor=blue,urlcolor=blue]{hyperref}

\newcommand{\dm}[1]{\Delta m^2_{#1}}
\newcommand{\dmbar}[1]{\overline{\Delta m}^{2}_{#1}}

\newcommand{\Dcosd}{\Delta\!\cos\delta}

\title{Probing CPT Violation in the Leptonic CP Phase with Disappearance Data Alone:
Effective-Splitting Structure, Matter Effects and Prospects at DUNE and Hyper-Kamiokande}

\author{Baktiar Wasir Farooq$^1$, Khushi Pandey$^1$, and Bipin Singh Koranga$^1$\\[4pt]
{\small $^1$Department of Physics, Kirori Mal College, University of Delhi, Delhi 110007, India}}

\begin{document}
\maketitle

\begin{abstract}
It was recently shown that CP violation in the lepton sector can in principle be discovered
with disappearance measurements alone, by using unitarity of the PMNS matrix to access
$\cos\delta$ from $\nu_e$ and $\nu_\mu$ survival probabilities~\cite{Denton:2023}.
We extend this logic to CPT violation by treating neutrinos and antineutrinos as governed by
independent unitary matrices $U$ and $\bar U$, and define the phase-sector observable
$\Dcosd \equiv \cos\delta-\cos\bar\delta$, which needs no appearance channel.
We establish three results.
(i)~\emph{Structure:} at leading order in $\dm{21}/\dm{31}$ the phase enters $\nu_\mu$
disappearance only through the effective atmospheric splitting $\dm{\mu\mu}$, so that
$\Dcosd=(\dm{\mu\mu}-\dmbar{\mu\mu})/\kappa$ with
$\kappa=s_{13}\sin2\theta_{12}\tan\theta_{23}\,\dm{21}\simeq1.0\times10^{-5}\,\mathrm{eV}^2$
(0.41\% of $\dm{31}$).
The phase sector is therefore separable from a CPT-violating splitting difference only through
higher-order terms or external information, and the six independent disappearance-only CPT
observables reduce to five.
(ii)~\emph{Matter:} with exact three-flavour propagation along a PREM chord we show that
ignoring matter shifts the fitted $\Dcosd$ by $\mathcal O(1)$ once $\theta_{23}$ and $\dm{31}$
float, whereas a forward model with an uncertain density adds a bias of at most 0.15
(independent splittings) or 0.012 (CPT-even splittings) for $\delta\rho/\rho\le5\%$.
(iii)~\emph{Reach:} in a Fisher forecast that includes energy resolution, normalisation and
spectral-tilt systematics, a density nuisance, electron-row priors and a joint
DUNE+Hyper-Kamiokande fit of both polarities, we find $\sigma(\Dcosd)=0.86$ for CPT-even
splittings at illustrative nominal statistics (2.0 for DUNE alone, $\ge5.6$ if the splittings
are fully independent).
A $3\sigma$ test of a maximal $\Dcosd$ requires about twice the nominal statistics with
CPT-even splittings, but $\sim30$ times if $\dm{31}-\dmbar{31}$ is only known to 0.3\%.
The calculation is a transparent forecast and not a replacement for a collaboration-level
simulation; it quantifies what a disappearance-only CPT test of the phase sector requires.
\end{abstract}


\section{Introduction}

CPT invariance is a cornerstone of local, Lorentz-invariant quantum field theory
\cite{Luders,SW}, and its violation would signal physics beyond the Standard Model, as
motivated by string-inspired Lorentz-violating operators \cite{KM,DK} and by early attempts
to reconcile discrepant data sets with different mass-squared splittings for neutrinos and
antineutrinos \cite{MY,BBLS}. The conventional test is the direct comparison
\begin{equation}
  P(\nu_\alpha\to\nu_\beta;L,E)=P(\bar\nu_\beta\to\bar\nu_\alpha;L,E),
  \label{eq:cpt}
\end{equation}
which for disappearance ($\alpha=\beta$) reads $P(\nu_\alpha\to\nu_\alpha)=P(\bar\nu_\alpha\to\bar\nu_\alpha)$,
and which has been used, for example, to contrast $\nu_e$ disappearance in the gallium anomaly
with $\bar\nu_e$ disappearance at reactors \cite{GL}.

This direct test is not a clean discovery channel. A neutrino crossing the Earth acquires the
matter potential $a=2\sqrt2\,G_FN_eE$, which enters with opposite sign for antineutrinos
\cite{W,MS}. A CPT-conserving Standard-Model oscillation therefore gives
$P(\nu_\mu\to\nu_\mu)\neq P(\bar\nu_\mu\to\bar\nu_\mu)$ in matter, and an error in the assumed
density profile reshuffles this asymmetry into something that can mimic or mask genuine CPT
violation (fake CPT, studied for long-baseline geometries in Refs.~\cite{BWPP,Cervera,Freund,Akhmedov}).
Here we ask, inspired by Ref.~\cite{Denton:2023}, whether disappearance data alone can be
organised into an observable that (i) is sensitive to CPT violation in the CP-phase sector and
(ii) has a matter contamination that is computable.

\paragraph{What is new here.}
Denton's disappearance-only construction \cite{Denton:2023} concerns a single, CPT-conserving
sector in vacuum. Matter-induced fake CPT violation \cite{BWPP,Cervera,Freund,Akhmedov} has been
studied for appearance and total-rate observables. The present work contributes:
(a)~the extension of the disappearance-only construction to independent $U,\bar U$ and the
observable $\Dcosd$ (Sec.~\ref{sec:vac});
(b)~an exact analytic identification of how $\cos\delta$ enters $\nu_\mu$ disappearance, which
connects the construction to the effective-splitting literature
\cite{NPZ,MNPZ,PZ2025} and shows that $\Dcosd$ is degenerate at leading order with a CPT-odd
difference of effective atmospheric splittings (Sec.~\ref{sec:eff}); this reduces the number of
independent observables and fixes what external input is required;
(c)~a forward-model extraction prescription and a quantitative evaluation of the matter
contamination on a PREM chord, including the vacuum-inversion failure and the density-induced
bias (Secs.~\ref{sec:matter}--\ref{sec:results});
and (d)~a Fisher forecast with resolution, systematics, density and electron-row priors for
DUNE, Hyper-Kamiokande (HK) and their combination, together with the exposure and
external-constraint requirements (Sec.~\ref{sec:results}).

\section{Parameter counting in vacuum}
\label{sec:vac}

We allow the neutrino and antineutrino sectors to be governed by independent unitary matrices
$U(\theta_{12},\theta_{13},\theta_{23},\delta)$ and
$\bar U(\bar\theta_{12},\bar\theta_{13},\bar\theta_{23},\bar\delta)$ with independent
splittings $\dm{ij}$, $\dmbar{ij}$, the standard phenomenological framework \cite{DK,BBLS}.
CPT is recovered for $U=\bar U$, $\dm{ij}=\dmbar{ij}$. In vacuum the survival probability of
flavour $\alpha$ is
\begin{equation}
  P(\nu_\alpha\to\nu_\alpha)=1-4\sum_{i>j}|U_{\alpha i}|^2|U_{\alpha j}|^2\sin^2\Delta_{ij},
  \qquad \Delta_{ij}=\frac{\dm{ij}L}{4E},
  \label{eq:Pvac}
\end{equation}
and identically for antineutrinos with barred quantities. A sufficiently precise disappearance
spectrum fixes the coefficients $C^\alpha_{ij}\equiv|U_{\alpha i}|^2|U_{\alpha j}|^2$ and hence
\begin{equation}
  |U_{\alpha i}|=\left(\frac{C^\alpha_{ij}C^\alpha_{ik}}{C^\alpha_{jk}}\right)^{1/4}
  \quad (i,j,k\ \text{all different})\ \cite{Denton:2023}.
  \label{eq:Uai}
\end{equation}
The $\nu_e$ ($\bar\nu_e$) row depends only on $\theta_{12},\theta_{13}$
($\bar\theta_{12},\bar\theta_{13}$). A precise $\bar\nu_e$ disappearance measurement
(JUNO \cite{JUNO}) fixes the antineutrino row; the neutrino $e$-row is accessible only through
solar experiments with matter corrections. The $\nu_\mu$ row depends on all four parameters:
\begin{align}
  |U_{\mu2}|^2&=c_{12}^2c_{23}^2+s_{12}^2s_{23}^2s_{13}^2-2c_{12}s_{12}c_{23}s_{23}s_{13}\cos\delta,
  \label{eq:Umu2}\\
  |U_{\mu3}|^2&=s_{23}^2c_{13}^2.
  \label{eq:Umu3}
\end{align}
Given $\theta_{12},\theta_{13}$ from the $e$-row, Eq.~\eqref{eq:Umu3} fixes $\theta_{23}$ and
Eq.~\eqref{eq:Umu2} inverts uniquely,
\begin{equation}
  \cos\delta=\frac{c_{12}^2c_{23}^2+s_{12}^2s_{23}^2s_{13}^2-|U_{\mu2}|^2}
  {2c_{12}s_{12}c_{23}s_{23}s_{13}},
  \label{eq:cosd}
\end{equation}
with no sign ambiguity since $|U_{\mu2}|^2$ is linear in $\cos\delta$. The identical
construction in the antineutrino sector gives $\cos\bar\delta$. As in the CP case,
$\mathrm{sign}(\sin\delta)$ is not accessible; what is accessible is whether
\begin{equation}
  \Dcosd\equiv\cos\delta-\cos\bar\delta
  \label{eq:Dcosd}
\end{equation}
vanishes, together with the CPT-even tests $\theta_{ij}=\bar\theta_{ij}$,
$\dm{ij}=\dmbar{ij}$. Taken at face value this gives up to six disappearance-only CPT
observables. Section~\ref{sec:eff} shows that, once splittings are allowed to differ, this
counting is too generous. We assume normal ordering throughout.

\section{How the phase enters $\nu_\mu$ disappearance: effective-splitting structure}
\label{sec:eff}

Equation~\eqref{eq:Uai} treats the coefficients $C^\alpha_{ij}$ as separately measurable. In a
real spectrum they multiply $\sin^2\Delta_{ij}$ with $\Delta_{31}\simeq\Delta_{32}$, so they
are not independent. Differentiating Eq.~\eqref{eq:Pvac} for $\alpha=\mu$ with respect to
$\cos\delta$ at fixed other parameters gives, using
$\partial|U_{\mu1}|^2/\partial\cos\delta=-\partial|U_{\mu2}|^2/\partial\cos\delta
=\tfrac12\sin2\theta_{12}\sin2\theta_{23}s_{13}$ (Eq.~\eqref{eq:Umu2} and unitarity of the row),
the exact vacuum result
\begin{equation}
  \frac{\partial P_{\mu\mu}}{\partial\cos\delta}=-2\sin2\theta_{12}\sin2\theta_{23}\,s_{13}
  \Big[\big(|U_{\mu2}|^2-|U_{\mu1}|^2\big)\sin^2\Delta_{21}
  +s_{23}^2c_{13}^2\sin(\Delta_{31}+\Delta_{32})\sin\Delta_{21}\Big].
  \label{eq:dP}
\end{equation}
(We verified Eq.~\eqref{eq:dP} numerically against exact propagation to $2\times10^{-11}$.)
The second term dominates: it is first order in $\Delta_{21}$, whereas the first term is second
order. This term has the functional form $\sin(2\Delta_{31})\cdot\Delta_{21}\propto\sin(2\Delta_{31})/E$,
which is exactly the form generated by a shift of the atmospheric splitting in the leading term
$\sin^22\theta_{23}\sin^2\Delta_{31}$. Hence, to first order in $\dm{21}$, $\nu_\mu$
disappearance is governed by a single effective splitting \cite{NPZ,MNPZ}
\begin{equation}
  \dm{\mu\mu}=\dm{31}-c_{12}^2\dm{21}+\kappa\cos\delta,
  \qquad
  \kappa\equiv s_{13}\sin2\theta_{12}\tan\theta_{23}\,\dm{21}\simeq1.02\times10^{-5}\ \mathrm{eV}^2,
  \label{eq:dmmumu}
\end{equation}
where $\kappa$ is 0.41\% of $\dm{31}$ for the benchmark parameters of Sec.~\ref{sec:num}. The
analogous quantity in $\bar\nu_e$ disappearance is $\dm{ee}=\dm{31}-s_{12}^2\dm{21}$,
independent of $\delta$, so that
$\dm{ee}-\dm{\mu\mu}=\dm{21}(\cos2\theta_{12}-s_{13}\sin2\theta_{12}\tan\theta_{23}\cos\delta)$
\cite{MNPZ,PZ2025}. This is the sum-rule form of the disappearance-only extraction of
$\cos\delta$: instead of inverting Eq.~\eqref{eq:cosd} coefficient by coefficient, $\cos\delta$
is a difference between two effective splittings.

Two consequences follow for the CPT observable.

\paragraph{(1) Degeneracy with a splitting difference.}
If the neutrino and antineutrino $e$-rows are CPT-even,
\begin{equation}
  \Dcosd=\frac{\dm{\mu\mu}-\dmbar{\mu\mu}}{\kappa}+\mathcal O(\dm{21}\ \text{corrections}),
  \label{eq:degen}
\end{equation}
i.e.\ $\Dcosd=1$ is equivalent to a 0.41\% difference between the $\nu_\mu$ and
$\bar\nu_\mu$ atmospheric splittings. The phase-sector observable cannot be distinguished at
leading order from CPT violation in $\dm{31}$: they are one parameter combination. This is the
analytic origin of the strong correlations found numerically in Sec.~\ref{sec:results}
($-0.92$ for DUNE and $-0.9999$ for HK in the marginalised fit). The six independent
observables of Sec.~\ref{sec:vac} therefore reduce to five at leading order
($\Delta\theta_{12}$, $\Delta\theta_{13}$, $\Delta\theta_{23}$, $\Delta\dm{21}$ and one of
$\{\Dcosd,\Delta\dm{31}\}$). The separation of the two is possible only if
(a)~$\dm{31}-\dmbar{31}$ is constrained externally,
(b)~higher-order terms in $\dm{21}$ and in matter break the degeneracy (quantified in
Sec.~\ref{sec:results}), or
(c)~$\dm{ee}$ is measured in both polarities.

\paragraph{(2) A structural gap in the neutrino sector.}
Reactor experiments measure $\dm{ee}$ for $\bar\nu_e$ at sub-percent precision, which
constrains the antineutrino sector. No present or planned experiment measures $\nu_e$
disappearance at the atmospheric splitting with comparable precision, and solar data constrain
$\theta_{13}$ and $\dm{21}$ for neutrinos only weakly. In the fully general framework with
independent $U,\bar U$, the neutrino-sector $\cos\delta$ is therefore not determined by
disappearance data alone. Disappearance-only inference of $\Dcosd$ is meaningful in the
restricted class of models in which the splittings and $e$-rows are CPT-even (which includes
the SME operators that act only on the mixing phases), and Sec.~\ref{sec:results} treats the
splitting prior $\sigma_{31}$ on $\dm{31}-\dmbar{31}$ as a continuous parameter interpolating
between the two cases.

\section{Extraction in matter: forward model and parameter map}
\label{sec:matter}

In matter the quantities measured by an experiment are not the vacuum $|U_{\alpha i}|$ but
effective ones that depend on $a$, $E$ and the density profile. Eqs.~\eqref{eq:Uai}--\eqref{eq:cosd}
should therefore be understood as acting on fundamental parameters, with matter entering only
through the forward model. For a density profile $\rho(x)$,
\begin{align}
  H_\nu&=\frac1{2E}\Big[U\,\mathrm{diag}(0,\dm{21},\dm{31})\,U^\dagger+\mathrm{diag}(a,0,0)\Big],
  \label{eq:Hnu}\\
  H_{\bar\nu}&=\frac1{2E}\Big[\bar U^{*}\,\mathrm{diag}(0,\dmbar{21},\dmbar{31})\,\bar U^{T}-\mathrm{diag}(a,0,0)\Big],
  \label{eq:Hnubar}
\end{align}
with $a=2\sqrt2\,G_FN_eE$ (the sign flip and complex conjugation are the only places the two
sectors differ for $U=\bar U$). The observed spectra are
$P_{\mu\mu}(E)=\big|\langle\nu_\mu|\mathcal T\exp(-i\!\int H\,dx)|\nu_\mu\rangle\big|^2$
and its barred counterpart. The procedure is:
\begin{enumerate}
  \item Take $(\theta_{12},\theta_{13},\dm{21})$ from the $\nu_e$ row (solar plus KamLAND-type
  data, with matter corrections inside their forward model) and
  $(\bar\theta_{12},\bar\theta_{13},\dmbar{21})$ from JUNO, together with priors on the
  remaining parameters as in Sec.~\ref{sec:num}.
  \item Fit $(\theta_{23},\dm{31},\cos\delta)$ to the $\nu_\mu$ spectrum and
  $(\bar\theta_{23},\dmbar{31},\cos\bar\delta)$ to the $\bar\nu_\mu$ spectrum using
  Eqs.~\eqref{eq:Hnu}--\eqref{eq:Hnubar} with an assumed profile $\rho_0(x)$ and a density
  nuisance parameter.
  \item Form $\Dcosd$ from the fitted fundamental parameters, with uncertainty obtained by
  profiling over all nuisance parameters.
\end{enumerate}
The effective-in-matter mixing parameters are never inverted by hand; they are outputs of the
forward model. Because the Earth chord is symmetric under $x\to L-x$, $P_{\alpha\alpha}$ is
even in $\delta$ (from $P_{\alpha\beta}(\delta)=P_{\beta\alpha}(-\delta)$), so even in matter
the disappearance data depend on the phase only through $\cos\delta$, preserving the structure
of Eq.~\eqref{eq:cosd}. We verified numerically that $|P(\delta)-P(-\delta)|<10^{-15}$ for the
PREM chords used below. The leading analytic matter dependence is summarised in
Appendix~\ref{app:A}.

\section{Numerical framework}
\label{sec:num}

\subsection{Propagation and Earth model}

We use exact three-flavour propagation (diagonalisation of Eqs.~\eqref{eq:Hnu}--\eqref{eq:Hnubar}
layer by layer) with $V=\sqrt2G_FN_e=7.63\times10^{-14}\,(\rho/\mathrm{g\,cm^{-3}})\,Y_e$~eV and
$Y_e=0.5$. The Earth is a symmetric chord through a continental PREM-like structure (upper
crust 2.60, lower crust 2.90 and upper-mantle lid 3.38~g/cm$^3$ with boundaries at 15~km,
24.4~km and 80~km depth): for $L=1285$~km (DUNE) the chord has legs of 171, 151 and 320~km in
the three layers on each side (mean density 3.06~g/cm$^3$), and for $L=295$~km (HK) it stays in
the upper crust at 2.60~g/cm$^3$. Benchmark parameters (normal ordering) are
$\theta_{12}=33.4^\circ$, $\theta_{13}=8.6^\circ$, $\theta_{23}=45^\circ$,
$\dm{21}=7.41\times10^{-5}$~eV$^2$, $\dm{31}=2.51\times10^{-3}$~eV$^2$ and true
$\delta=\bar\delta=197^\circ$ unless stated. All calculations were validated against the
analytic vacuum probability (agreement to $10^{-15}$), the symmetry $P(\delta)=P(-\delta)$, the
exact Jarlskog identity used below (Eq.~\eqref{eq:J2}) and Eq.~\eqref{eq:dP}.

\subsection{Event model and statistical treatment}

Each experiment--polarity pair is a binned reconstructed-energy spectrum,\\
$D_i=(1+n+t\,x_i)\sum_jK_{ij}f_jP_{\mu\mu}(E_j)$, with a toy unoscillated spectrum $f(E)$, a
Gaussian energy-resolution kernel $K_{ij}$, a normalisation nuisance $n$ and a linear
spectral-tilt nuisance $t$ (both with 5\% priors, $x_i\in[-1,1]$ across the range). Spectra
are: DUNE, 0.5--6~GeV in 55 bins, $f\propto E^2e^{-E/1.25\,\mathrm{GeV}}$ (peak near 2.5~GeV),
resolution 15\%; HK, 0.2--1.5~GeV in 52 bins, narrow log-normal peak at 0.6~GeV, resolution
10\%. The density enters through a nuisance $\rho\to\rho(1+\epsilon)$, $\epsilon\sim2\%$, per
experiment and common to both polarities. The reference statistics are $N_D=2\times10^4$ and
$N_H=5\times10^4$ unoscillated events per polarity inside the reconstructed window; these are
round numbers of the same order as published DUNE disappearance rates ($\sim10^4$ oscillated
$\nu_\mu,\bar\nu_\mu$ events for the nominal 7-year run with the standard flux, rising to
$\sim7\times10^4$ for the $\tau$-optimised flux \cite{Ghoshal}) and are not official rates.
Results are given for an exposure multiplier $m$ (all $N\to mN$) because the Fisher information
scales linearly with $m$.

The parameter vector contains, for each sector,
$(\theta_{12},\theta_{13},\theta_{23},\cos\delta,\dm{21},\dm{31})$, the two density nuisances
and the eight norm/tilt nuisances (22 parameters in total). The Poisson Fisher matrix
$F_{ab}=\sum_i\partial_aD_i\,\partial_bD_i/D_i$ is built from central finite differences of the
exact propagation and combined with Gaussian priors:
\begin{itemize}
  \item \emph{Electron-row priors:} relative uncertainties on $\sin^2\theta_{12}$,
  $\sin^2\theta_{13}$ and $\dm{21}$ of 0.5\%, 3\% and 0.5\% (reactor-like, representative of
  JUNO and Daya Bay-class precision), applied to both sectors in the CPT-even $e$-row
  hypothesis. A solar-only neutrino-sector alternative (7\%, 100\%, 20\%) is considered in
  Sec.~\ref{sec:sens}.
  \item \emph{Splitting prior:} a Gaussian prior of relative width $\sigma_{31}$ on
  $\dm{31}-\dmbar{31}$. Here $\sigma_{31}=\infty$ means fully independent splittings,
  $\sigma_{31}=10^{-4}$ (tied) means CPT-even splittings, and intermediate values describe
  external constraints.
\end{itemize}
$\sigma(\Dcosd)$ is obtained from the covariance matrix as $\sqrt{v^TF^{-1}v}$ with
$v=e_{\cos\delta}-e_{\cos\bar\delta}$, so correlations between the two sectors induced by shared
nuisance parameters are included. Because $\Dcosd\in[-2,2]$, we compare $\sigma(\Dcosd)$ with
0.65, the value at which $|\Dcosd|=1.96$ (the maximum for $\delta=197^\circ$) is a $3\sigma$
effect.

\subsection{Validation against the constant-density limit}

Replacing the PREM chord by constant density (2.85~g/cm$^3$ for DUNE, 2.60~g/cm$^3$ for HK,
60 uniform bins, uniform $\sigma_P$, only $\cos\delta$ free or $(\cos\delta,\theta_{23},\dm{31})$
free per sector) the code gives $\max|P_{\mu\mu}-\bar P_{\mu\mu}|=0.027$ (DUNE), 0.003 (HK);
$\max|\partial P_{\mu\mu}/\partial\cos\delta|=0.028$, 0.016; $\sigma(\Dcosd)/\sigma_P=22$, 36
(others fixed) and 59, $2.4\times10^3$ (marginalised); and
$\mathrm{corr}(\cos\delta,\dm{31})=-0.923$ (DUNE), $-0.9999$ (HK). The density bias for
independent splittings in Sec.~\ref{sec:matterc} (0.03--0.15 at DUNE) is consistent with the
corresponding constant-density estimates. Ignoring matter in the extraction with only
$\cos\delta$ free gives a spurious $|\Dcosd|=0.098$ (DUNE) and 0.011 (HK) in the
constant-density setting.

\section{Results}
\label{sec:results}

\begin{figure}[t]
  \centering
  \includegraphics[width=\textwidth]{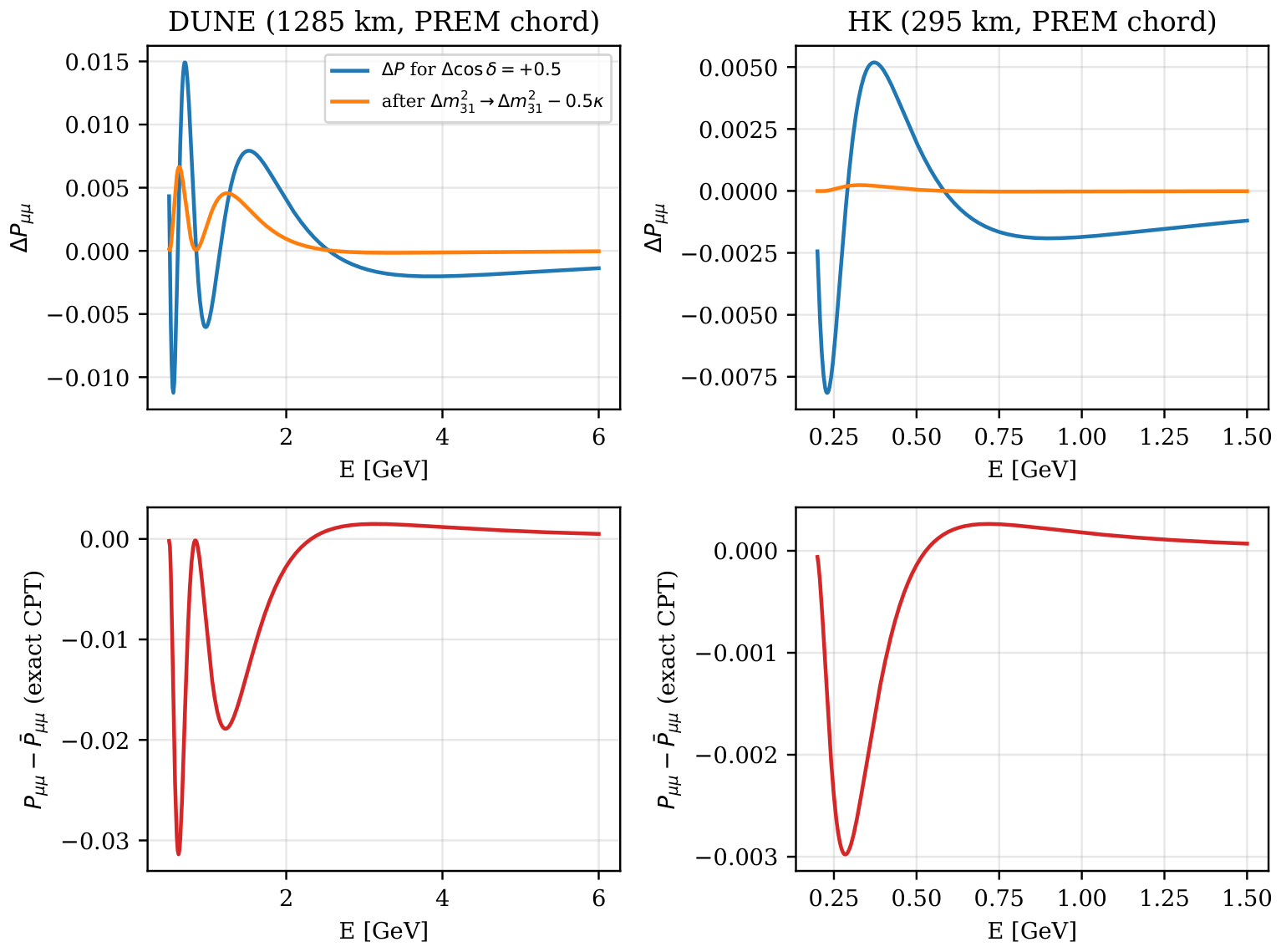}
  \caption{Top: change of $P_{\mu\mu}$ for $\Dcosd=+0.5$ (blue) and after the compensating
  shift of $\dm{31}$ by $-0.5\kappa$ (orange) for DUNE and HK on PREM chords. Bottom:
  Standard-Model matter asymmetry $P_{\mu\mu}-\bar P_{\mu\mu}$ for exact CPT.}
  \label{fig:1}
\end{figure}

\subsection{Degeneracy of the phase with the effective splitting}

Figure~\ref{fig:1} shows the change of $P_{\mu\mu}$ for $\Dcosd=+0.5$ and the residual after
compensating by $\dm{31}\to\dm{31}-0.5\kappa$. In HK the compensation cancels the signal almost
completely (the rms residual is 2--8\% of the signal depending on matter, essentially one
parameter), while for DUNE the residual is 15\% in vacuum and 44\% with the PREM chord. The
non-degenerate part arises from the second-order terms in Eq.~\eqref{eq:dP}, the $\dm{21}$
corrections to Eq.~\eqref{eq:dmmumu}, and matter. It sits at low energies, $E\lesssim1.5$~GeV,
where the signal oscillates quickly; its extraction therefore requires good resolution
(Sec.~\ref{sec:sens}).

\subsection{Matter contamination}
\label{sec:matterc}

\paragraph{Standard-Model asymmetry.}
The maximum $|P_{\mu\mu}-\bar P_{\mu\mu}|$ with exact CPT conservation is 0.032 for the DUNE
PREM chord and 0.003 for HK (Fig.~\ref{fig:1}, bottom), to be compared with
$\max|\partial P_{\mu\mu}/\partial\cos\delta|\simeq0.03$ (DUNE) and 0.016 (HK).

\paragraph{Vacuum inversion.}
Fitting a vacuum model (matter switched off) to noise-free PREM data generated with exact CPT,
with $\theta_{23}$ and a common $\dm{31}$ free in each sector, gives a fitted $\Dcosd=-0.44$
(DUNE alone) and $-0.16$ (DUNE+HK), with the antineutrino phase driven to the physical boundary
$\cos\bar\delta=+1$. If the splittings are independent the fit runs to the opposite boundaries
($\Dcosd=+2$). The best-fit $\chi^2$ of the vacuum model at nominal statistics is 0.6--0.9,
i.e.\ the data cannot by themselves reject it: the matter effect on $\nu_\mu$ disappearance is
small in the sense of Ref.~\cite{DP2024}, but the induced shift in $\Dcosd$ is of the order of
its entire accessible range, because a 0.1\%-level matter shift of an effective splitting is
worth $\sim0.25$ units of $\cos\delta$ ($\kappa/\dm{31}=0.41\%$). The forward model is
therefore mandatory even though matter is a small effect in the disappearance probabilities
themselves.

\begin{table}[t]
  \centering
  \caption{Linearised bias $|\Dcosd|_{\rm floor}$ from a common fractional density error, with
  the density held fixed in the fit. Reference statistics ($N_D=2\times10^4$,
  $N_H=5\times10^4$), PREM chords, norm/tilt nuisances with 5\% priors, $e$-row priors
  included. The last column is the statistical $\sigma(\Dcosd)$ for that fit configuration.}
  \label{tab:1}
  \begin{tabular}{llcccc}
    \toprule
    Experiment & Splittings & $\delta\rho/\rho=1\%$ & 2\% & 5\% & $\sigma_{\rm stat+syst}$\\
    \midrule
    DUNE    & independent & 0.030  & 0.059  & 0.150 & 7.0\\
    DUNE+HK & independent & 0.040  & 0.080  & 0.203 & 5.6\\
    DUNE    & CPT-even    & 0.0023 & 0.0046 & 0.012 & 2.0\\
    DUNE+HK & CPT-even    & 0.0007 & 0.0014 & 0.0037 & 0.86\\
    \bottomrule
  \end{tabular}
\end{table}

\begin{table}[t]
  \centering
  \caption{$\sigma(\Dcosd)$ at reference statistics as ingredients are added (cumulative).
  Columns: prior on $\dm{31}-\dmbar{31}$ ($\infty$ = independent, 0 = CPT-even). HK alone (not
  listed in the ladder) gives 815 and 2.96 for $\infty$ and 0 respectively with all
  ingredients.}
  \label{tab:2}
  \begin{tabular}{lcccccccc}
    \toprule
    & \multicolumn{4}{c}{DUNE only} & \multicolumn{4}{c}{DUNE+HK}\\
    \cmidrule(lr){2-5}\cmidrule(lr){6-9}
    $\sigma_{31}$ & $\infty$ & 1\% & 0.3\% & 0 & $\infty$ & 1\% & 0.3\% & 0\\
    \midrule
    Stat.\ only ($e$-row, $\rho$, norm, tilt fixed) & 2.94 & 2.12 & 1.60 & 1.50 & 2.56 & 1.83 & 0.95 & 0.67\\
    + $e$-row priors   & 2.94 & 2.12 & 1.60 & 1.51 & 2.56 & 1.83 & 0.95 & 0.67\\
    + norm/tilt (5\%)  & 7.00 & 2.91 & 2.15 & 2.05 & 5.56 & 2.37 & 1.12 & 0.86\\
    + density (2\%)    & 7.00 & 2.91 & 2.15 & 2.05 & 5.57 & 2.37 & 1.12 & 0.86\\
    \bottomrule
  \end{tabular}
\end{table}

\paragraph{Density bias.}
Fitting with the profile fixed at $\rho_0$ to data generated at $\rho_0(1+\epsilon)$, with
$(\cos\delta,\theta_{23},\dm{31})$ and the $e$-row/norm/tilt nuisances free, we obtain the
biases of Table~\ref{tab:1}. The density bias is subdominant to the statistical-plus-systematic
error in every configuration (by a factor $\ge40$ for $\delta\rho/\rho\le5\%$ with CPT-even
splittings), and treating the density as a nuisance with a 2\% prior increases
$\sigma(\Dcosd)$ by less than 0.5\% (Table~\ref{tab:2}). Matter \emph{ignorance} is therefore a
severe problem, whereas matter \emph{uncertainty} on a PREM chord is not.

\subsection{Sensitivity}
\label{sec:sens}

\paragraph{Error budget.}
Table~\ref{tab:2} shows $\sigma(\Dcosd)$ as ingredients are added, for several splitting
priors. The uncertainty is dominated by the splitting degeneracy and by the shape/normalisation
freedom (which partly mimics the degenerate direction), not by the density or the $e$-row.
Combining DUNE and HK helps strongly when the splittings are tied, because HK pins down
$\dm{\mu\mu}$ and $\theta_{23}$ with high statistics while DUNE's longer $L/E$ supplies the
non-degenerate part of the signal, but it does not help when the splittings are independent
(Eq.~\eqref{eq:degen}): there $\sigma(\Dcosd)\ge5.6$ exceeds the whole range $[-2,2]$.

\begin{figure}[t]
  \centering
  \includegraphics[width=\textwidth]{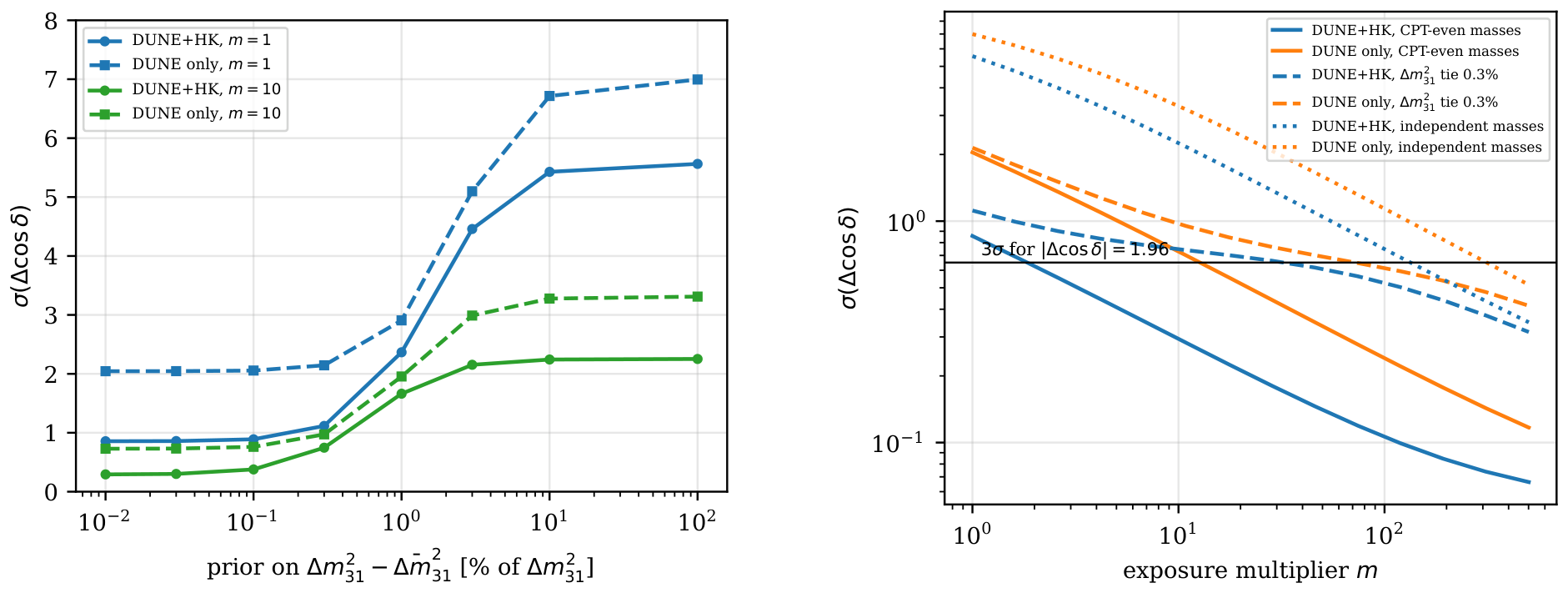}
  \caption{Left: $\sigma(\Dcosd)$ versus the prior on $\dm{31}-\dmbar{31}$ for exposure
  multipliers $m=1$ and 10. Right: $\sigma(\Dcosd)$ versus exposure multiplier $m$ (all
  $N\to mN$) for CPT-even, 0.3\%-tied and independent splittings; horizontal line: $3\sigma$
  detection of $|\Dcosd|=1.96$.}
  \label{fig:2}
\end{figure}

\paragraph{Splitting prior.}
Figure~\ref{fig:2} shows how $\sigma(\Dcosd)$ interpolates between the independent and
CPT-even cases. At reference statistics the combined fit degrades from 0.86 to 1.1 when
$\sigma_{31}$ goes from 0 to 0.3\% and to 2.4 at 1\%, so the external constraint on
$\dm{31}-\dmbar{31}$ must be better than about 0.3\%, comparable to $\kappa/\dm{31}$ itself,
to preserve the sensitivity.

\begin{table}[t]
  \centering
  \caption{Exposure multiplier $m$ (relative to $N_D=2\times10^4$, $N_H=5\times10^4$ per
  polarity) required to reach the stated $\sigma(\Dcosd)$. $\sigma=0.65$ is a $3\sigma$
  detection of the maximal $|\Dcosd|=1.96$; $\sigma=1.0$ is a $\sim2\sigma$ detection of the
  same value.}
  \label{tab:3}
  \begin{tabular}{lcccc}
    \toprule
    & \multicolumn{2}{c}{$\sigma=0.65$} & \multicolumn{2}{c}{$\sigma=1.0$}\\
    \cmidrule(lr){2-3}\cmidrule(lr){4-5}
    Fit & CPT-even & 0.3\% tie & CPT-even & 0.3\% tie\\
    \midrule
    DUNE only & 12.7 & 72 & 5.1 & 9.1\\
    DUNE+HK   & 1.8  & 33 & 0.7 & 1.6\\
    \bottomrule
  \end{tabular}
\end{table}

\paragraph{Resolution.}
With CPT-even splittings, systematics and density included, $\sigma(\Dcosd)$ for DUNE alone
(DUNE/HK resolution in parentheses) is 1.48 (5\%/3\%), 1.74 (10\%/5\%), 2.05 (15\%/10\%),
2.40 (20\%/15\%) and 2.80 (25\%/20\%), and 0.69, 0.73, 0.86, 1.02, 1.22 for DUNE+HK. A
factor-two improvement in resolution is worth $\sim$15--20\% in sensitivity, less than a
factor $\sim1.4$ in exposure would give; resolution matters but is not decisive.

\paragraph{Exposure.}
Figure~\ref{fig:2} (right) and Table~\ref{tab:3} give the exposure multiplier needed. With
CPT-even splittings the combined DUNE+HK fit reaches $3\sigma$ for a maximal $\Dcosd$ at
$m\simeq1.8$ (i.e.\ $N_D\simeq3.7\times10^4$, $N_H\simeq9\times10^4$), while DUNE alone needs
$m\simeq13$. If the splitting difference is known only to 0.3\%, the requirement becomes
$m\simeq33$ (joint) and $m\simeq72$ (DUNE alone).

\paragraph{Neutrino-sector $e$-row.}
With CPT-even splittings, DUNE+HK and $m=10$, $\sigma(\Dcosd)=0.29$ for reactor-like $e$-row
priors in both sectors and 0.30 if the neutrino-sector $\sin^2\theta_{13}$ is known only to
10\%, but it degrades to 1.25 for solar-only neutrino-sector priors (7\%, 100\%, 20\% on
$\sin^2\theta_{12}$, $\sin^2\theta_{13}$, $\dm{21}$). A neutrino-sector $\sin^2\theta_{13}$
constraint at the $\lesssim10\%$ level, from a source other than $\bar\nu_e$ disappearance, is
therefore needed.

\subsection{Nonlinear check of the forecast}

To test the Gaussian approximation we generated noise-free (Asimov) PREM data with
$\delta=197^\circ$ in the neutrino sector and several values of $\bar\delta$, and fitted the
CPT-even-phase null hypothesis $\cos\delta=\cos\bar\delta$ (with CPT-even splittings and all
nuisances profiled) by nonlinear minimisation. Table~\ref{tab:4} compares the resulting
$\Delta\chi^2$ with the Fisher expectation $(\Dcosd/\sigma)^2$ for the combined fit at
reference statistics. The Fisher forecast is slightly conservative (by about 10\% in
$\Delta\chi^2$), and the benchmark that gives $\Delta\chi^2=5.5$ ($2.3\sigma$) at reference
statistics scales to a $5\sigma$ discovery at $m\simeq5$ for $\bar\delta=20^\circ$.

\begin{table}[t]
  \centering
  \caption{Nonlinear $\Delta\chi^2$ for the null $\cos\delta=\cos\bar\delta$ versus Fisher
  prediction, DUNE+HK, CPT-even splittings, reference statistics ($m=1$). $\Dcosd$ here is
  $\cos197^\circ-\cos\bar\delta$.}
  \label{tab:4}
  \begin{tabular}{cccc}
    \toprule
    $\bar\delta$ & $\Dcosd$ & $\Delta\chi^2$ (nonlinear) & $(\Dcosd/\sigma)^2$ (Fisher)\\
    \midrule
    $150^\circ$ & $-0.09$ & 0.01 & 0.01\\
    $100^\circ$ & $-0.78$ & 0.92 & 0.83\\
    $60^\circ$  & $-1.46$ & 3.21 & 2.89\\
    $20^\circ$  & $-1.90$ & 5.45 & 4.90\\
    \bottomrule
  \end{tabular}
\end{table}

\section{Discussion and scope}

\paragraph{Where the observable stands.}
The precision on $|U_{\mu2}|^2$ from $\nu_\mu$ disappearance is considerably weaker than what
appearance channels give on $\sin\delta$, and a difference of two such measurements is weaker
still; Ref.~\cite{Denton:2023} reports a discovery reach of about $1.6\sigma$ for CP violation
with six years of JUNO and thirteen years of DUNE. Our forecast makes the CPT version
quantitative: at the reference statistics no useful constraint exists unless the splittings
are CPT-even, in which case a combined DUNE+HK analysis reaches $\sigma(\Dcosd)\simeq0.9$ and
excludes only large phase differences. The sensitivity is $\propto m^{-1/2}$ and becomes
interesting ($\sigma<0.5$) for $m\gtrsim3$ with tied splittings, and is capped near 0.4--0.5 by
a 0.3\% splitting prior until $m\gtrsim100$.

\paragraph{Complementarity with other CPT tests.}
Equation~\eqref{eq:degen} shows that a measurement of $\Dcosd$ is equivalently a measurement
of $\dm{\mu\mu}-\dmbar{\mu\mu}$ at the $10^{-5}$~eV$^2$ level. The classic
$\nu_\mu/\bar\nu_\mu$ splitting comparisons are therefore the natural, and more sensitive,
channel for the same physics, and our result should be read as saying that disappearance data
constrain a combination of phase-type and splitting-type CPT violation and, in particular,
cannot constrain the phase part by itself. Appearance channels, whose phase dependence is
$\sin\delta$ and $\cos\delta$ at first order in $s_{13}$ \cite{Cervera,Freund}, break this
degeneracy but carry the larger matter contamination discussed in
Refs.~\cite{BWPP,Cervera,Freund,Akhmedov}.

\paragraph{The disappearance-only invariant.}
The antineutrino Jarlskog invariant \cite{Jarlskog} follows from
$|U_{e2}|,|U_{e3}|,|U_{\mu2}|,|U_{\mu3}|$ alone, in the same way as in
Ref.~\cite{Denton:2023}:
\begin{equation}
  J^2=|U_{e2}|^2|U_{\mu2}|^2|U_{e3}|^2|U_{\mu3}|^2-\frac14\Big(1-|U_{e2}|^2-|U_{\mu2}|^2-|U_{e3}|^2-|U_{\mu3}|^2
  +|U_{e2}|^2|U_{\mu3}|^2+|U_{e3}|^2|U_{\mu2}|^2\Big)^2.
  \label{eq:J2}
\end{equation}
We verified Eq.~\eqref{eq:J2} against $J=\mathrm{Im}(U_{e1}U_{\mu2}U_{e2}^*U_{\mu1}^*)$ to machine
precision. A nonzero $|J^2-\bar J^2|$ is a disappearance-only CPT observable, but it is blind
to whether the difference comes from the phase or from the CPT-even angles, whereas $\Dcosd$
isolates the phase sector. Lorentz-violating operators of different dimension in the
Standard-Model Extension generically predict different patterns among angles and phase
\cite{DK}, so separating phase-type from angle-type CPT violation carries model-discriminating
power that a bare $\Delta J^2$ does not; the matter caveats of Secs.~\ref{sec:matter} and
\ref{sec:results} apply equally.

\paragraph{Limitations.}
The forecast uses toy flux shapes, a Gaussian resolution, a two-parameter (norm, tilt)
systematic model, no wrong-sign, neutral-current or $\nu_\tau$ backgrounds, no near-detector
constraint and no atmospheric-neutrino input; the stated statistics are illustrative. These
ingredients affect the numerical values (typically at the level of tens of percent in
$\sigma$, from the dependence on normalisation and tilt priors seen in Table~\ref{tab:2}) but
not the structural conclusions: the leading-order degeneracy of Sec.~\ref{sec:eff}, the
necessity of a forward model, and the subdominance of density uncertainty on a PREM chord. A
full sensitivity study with official flux, cross-section, detector-response and wrong-sign
inputs, joint fits of both polarities in both experiments, and an explicit SME benchmark,
remains to be done and is the natural next step.

\section{Conclusion}

Disappearance data from reactor ($\bar\nu_e$), solar ($\nu_e$) and long-baseline ($\nu_\mu$,
$\bar\nu_\mu$) experiments determine $\cos\delta$ and $\cos\bar\delta$ conditional on
$\theta_{23}$ and the mass splittings in each sector, without any $\nu_e$ appearance. We showed
that, at leading order, $\cos\delta$ enters $\nu_\mu$ disappearance only through the effective
splitting $\dm{\mu\mu}$, so that $\Dcosd=(\dm{\mu\mu}-\dmbar{\mu\mu})/\kappa$ and the
phase-sector CPT observable is not separable from CPT violation in $\dm{31}$ without external
information; the neutrino sector additionally lacks a reactor-like $\dm{ee}$ measurement.
Ignoring matter is not an option, because the vacuum fit shifts $\Dcosd$ by $\mathcal O(1)$,
but on a PREM chord the density uncertainty produces a bias of at most 0.15 (independent) or
0.012 (CPT-even splittings) for $\delta\rho/\rho\le5\%$, far below the
statistical-plus-systematic error. In a forecast including resolution, systematics, density
and $e$-row priors, the combined DUNE+HK fit gives $\sigma(\Dcosd)=0.86$ at illustrative
statistics for CPT-even splittings; a $3\sigma$ test of a maximal phase difference needs about
twice these statistics with CPT-even splittings, and about thirty times if the splitting
difference is known only to 0.3\%. The channel is thus useful only for models that violate CPT
in the phase sector but not in the splittings, and only with an external $\sim0.1$--$0.3\%$
constraint on the neutrino--antineutrino splitting difference and a neutrino-sector
$\theta_{13}$ constraint at $\lesssim10\%$.

\section*{Acknowledgements}
The authors thank colleagues in the neutrino phenomenology group at Kirori Mal College,
University of Delhi, for useful discussions.

\appendix
\section{Matter correction: analytic structure}
\label{app:A}

The exact vacuum dependence on $\cos\delta$ is Eq.~\eqref{eq:dP}. Its second-order piece
follows from the cross term in $|U_{\mu1}|^2|U_{\mu2}|^2$,
\begin{equation}
  -4c_{23}^2\Big[c_{23}^2s_{12}^2c_{12}^2+s_{23}c_{23}s_{13}\sin2\theta_{12}\cos2\theta_{12}\cos\delta\Big]\sin^2\Delta_{21},
  \label{eq:cross}
\end{equation}
whose linear-in-$\cos\delta$ coefficient is $-4c_{23}^3s_{23}s_{13}\sin2\theta_{12}\cos2\theta_{12}$
(numerically checked against the standard parametrisation). The first-order piece,
$\propto\sin(\Delta_{31}+\Delta_{32})\sin\Delta_{21}$, is the term that Eq.~\eqref{eq:dmmumu}
absorbs into $\dm{\mu\mu}$.

To leading order in $\dm{21}/\dm{31}$ and $s_{13}$, the solar-sector matter effect rescales the
12 mixing and splitting through
\begin{equation}
  S\simeq\sqrt{\Big(\cos2\theta_{12}-\frac{c_{13}^2a}{\dm{21}}\Big)^2+\sin^22\theta_{12}},
  \qquad
  \bar S\simeq\sqrt{\Big(\cos2\theta_{12}+\frac{c_{13}^2a}{\dm{21}}\Big)^2+\sin^22\theta_{12}},
  \label{eq:S}
\end{equation}
the second following from $a\to-a$ for antineutrinos \cite{W,MS}. Since $S\neq\bar S$ for
$a\neq0$, the Standard-Model matter effect shifts the extracted $\Dcosd$ if the vacuum
inversion is used. The size of this shift for the atmospheric-scale part of the spectrum is the
one quantified numerically in Sec.~\ref{sec:matterc}; for propagation through the Earth the
effect on the effective atmospheric splitting is at the few$\times10^{-4}$ relative level
\cite{DP2024,DP2018}, equivalent to $\mathcal O(0.1)$ units of $\cos\delta$. These formulas
serve as a guide to the structure (sign flip, scaling with $a/\dm{21}$, vanishing for
$a\to0$); all numbers come from exact numerical propagation.

\section{Reproducibility}

The calculation uses only the layered constant-density three-flavour Hamiltonians of
Eqs.~\eqref{eq:Hnu}--\eqref{eq:Hnubar}, $V=\sqrt2G_FN_e\simeq7.63\times10^{-14}\,(\rho/\mathrm{g\,cm^{-3}})\,Y_e$~eV,
numerical diagonalisation, central finite differences (steps: $10^{-4}$~rad for angles,
$10^{-3}$ for $\cos\delta$, $10^{-8}$ and $10^{-7}$~eV$^2$ for $\dm{21}$, $\dm{31}$, $10^{-3}$
for $\rho$), Poisson Fisher matrices with Gaussian priors, and (for Table~\ref{tab:4} and the
vacuum-inversion test) nonlinear least squares with a Gaussian approximation to the Poisson
likelihood. The event spectra are $f_{\rm DUNE}\propto E^2e^{-E/1.25}$ and
$f_{\rm HK}\propto E^{-1}\exp[-(\ln E-\ln0.6)^2/(2\cdot0.3^2)]$, with the resolutions, bins and
statistics stated in Sec.~\ref{sec:num}. All of this is straightforward to reproduce with any
numerical package. A GLoBES-based version with official inputs is the natural next step.


\end{document}